\documentclass[aps,prl,reprint,superscriptaddress,longbibliography,floatfix,raggedbottom]{revtex4-1}
\usepackage{amsmath,amssymb,graphicx,bm}
\usepackage[hidelinks]{hyperref}
\begin{document}
\lefthyphenmin=3
\righthyphenmin=3
\title{One-Photon Threshold for a Finite Mean Time to First Emission}
\author{R. Wang}
\affiliation{College of Physics and Materials Science, Tianjin Normal University, Tianjin 300387, China}
\author{X. Z. Zhang}
\email{zhangxz@tjnu.edu.cn}
\affiliation{College of Physics and Materials Science, Tianjin Normal University, Tianjin 300387, China}
\affiliation{Interdisciplinary Center, Tianjin Normal University, Tianjin 300387, China}
\begin{abstract}
An atom can emit with certainty yet have an infinite mean waiting time. For a conserved driving quadrature, the mean at weak drive grows as the inverse square of the drive strength, so rare trials can dominate the average. For a finite-energy field, a node in the quadrature density at zero drive makes the full mean finite and requires at least one photon in mean occupation. Below one photon, interference between vacuum and two-photon amplitudes suppresses the probability of weak drives. For every positive budget in this range, the fraction still waiting at a sufficiently late deadline falls below the vacuum-calibrated bound for all coherent-state mixtures of the same mode within budget. A first-passage record can thus reveal changes in the weight of rare events even when its mean remains infinite.
\end{abstract}
\maketitle

\textit{Introduction.---}How many photons must a driving mode contain, on average, for an atom to emit in a finite mean time? A decaying atom eventually emits under any nonzero constant drive~\cite{Carmichael1989,Plenio1998}. A conserved field quadrature supplies a drive that varies between trials, and rare weak drives can make the mean wait infinite. A finite deadline caps each wait and defines a truncated mean. Can a field with mean occupation below one photon still have a smaller truncated mean than any classical preparation of the same mode within the same photon budget?

Field statistics change atomic relaxation and photon waiting times~\cite{Gardiner1986,Jagatap1991,Arnoldus1986}. Long waits can be set by weak scattering near zero momentum in subrecoil cooling~\cite{Bardou1994,Horvath2007,Schaufler1999} or by slow modes sampled in quantum walks~\cite{Friedman2017,Thiel2018,Rudner2009}. Single-quadrature statistics can reveal nonclassicality~\cite{Park2017} or test quantum non-Gaussianity~\cite{Wassner2025}. An atom coupled to the same quadrature gives a binary record of whether a photon arrives by a fixed deadline. The question is whether this record can exclude classical preparations when the full mean diverges. At fixed mean occupation the comparison includes mixtures with rare bright pulses~\cite{Yadin2018,Kwon2019}.

\begin{figure}[tbp]
\includegraphics[width=\columnwidth]{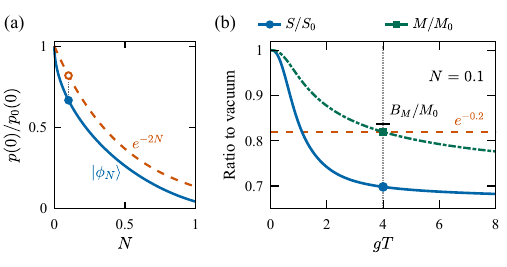}
\caption{Weak-drive suppression and the first-emission record below one photon. The atom starts in its ground state with $F=\kappa=0$, $\Gamma/g=4$, and ideal collection. (a) Zero-drive density relative to vacuum for $|\phi_N\rangle$ and the classical minimum (dashed). The points mark $N=0.1$. (b) Survival and truncated-mean ratios from the exact response at $N=0.1$. The dashed line is the common vacuum bound $c=e^{-0.2}$. At $gT=4$, $S/S_0\simeq0.698$ lies below it and $M/M_0\simeq0.8195$ lies below its stronger bound $B_M/M_0\simeq0.838$ (short black bar). The two curves cross the common bound at $gT\simeq1.122$ and $4.045$, respectively.}
\label{fig:window}
\end{figure}

At weak drive the mean wait grows as the inverse square of the drive strength. For a conserved quadrature, a finite full mean requires a node at zero drive, which costs at least one photon in the mode's initial mean occupation. The external drives are fixed. At a smaller positive budget, the two-photon amplitude can partially cancel the vacuum amplitude at zero drive. The leading reduction in the density is linear in that amplitude, and the photon cost is quadratic. At a sufficiently late deadline this leaves fewer trials waiting than any coherent-state mixture within the same budget (Fig.~\ref{fig:window}). The preparations differ in how often a long wait occurs even though their full means diverge.

\textit{How weak drives set the waiting time.---}An oscillator with annihilation operator $a$ drives a two-level atom initially in its ground state $|g\rangle$. In a rotating frame, the Hamiltonian and monitored emission operator are
\begin{equation}
 H=Fn+g(a+a^\dagger)\sigma_x,\qquad
 L=\sqrt\Gamma\,\sigma_-,\qquad n=a^\dagger a.
 \label{eq:model}
\end{equation}
Here $\hbar=1$, $|e\rangle$ is the excited state, $\sigma_-=|g\rangle\langle e|$, and $\sigma_x=\sigma_-+\sigma_-^\dagger$. Balanced red and blue sideband drives give the coupling $g>0$. Opposite detunings keep the atom resonant and set the rotating-frame oscillator frequency $F\ge0$~\cite{Pedernales2015}. At $F=0$ both tones are resonant. Coupling the internal states of a trapped ion to its motion offers a route to this Hamiltonian. The fixed blue-sideband drive supplies excitation even from mode vacuum. We assume Markovian atomic decay at rate $\Gamma>0$ and ideal collection. The input obeys $\operatorname{Tr}(n\rho)\le N$. We start with a lossless oscillator ($\kappa=0$). The tolerances below refer to this open-system model and are given in units of $g$.

The probability $S_\rho(t)$ that no atomic photon has arrived by $t$ is the trace of the unnormalized state conditioned on no emission~\cite{Dalibard1992},
\begin{equation}
 \begin{split}
 S_\rho(t)&=\operatorname{Tr}\!\left[e^{tA_F}(\rho\otimes|g\rangle\langle g|)e^{tA_F^\dagger}\right],\\
 A_F&=-iH-\frac\Gamma2|e\rangle\langle e|.
 \end{split}
 \label{eq:survival}
\end{equation}
Let $T_1$ be the time of the first emission and $T$ the deadline. The truncated mean is
\begin{equation}
 M_\rho(T)=\mathbb E_\rho\min(T_1,T)=\int_0^T S_\rho(t)\,dt.
 \label{eq:censored}
\end{equation}
The integral runs up to $T$, which is the recorded time for trials still waiting. The full mean is $\tau_\rho=M_\rho(\infty)$.

The classical benchmark comprises all positive mixtures of coherent states,
\begin{equation}
 \begin{gathered}
 \rho_{\rm cl}=\int|\alpha\rangle\langle\alpha|\,d\mu(\alpha),\qquad d\mu\ge0,\\
 \int d\mu=1,\qquad \int|\alpha|^2d\mu\le N.
 \end{gathered}
 \label{eq:classical}
\end{equation}
These states have a nonnegative Glauber--Sudarshan $P$ representation~\cite{Glauber1963,Sudarshan1963}. The budget bounds the mean and allows rare pulses of arbitrary intensity.

At $F=0$, the coupled quadrature $X=(a+a^\dagger)/\sqrt2$ is conserved. Its value $x$ fixes the drive $h_x=\sqrt2gx$ throughout a trial. The emission statistics average the atomic response over $p_\rho(x)=\langle x|\rho|x\rangle$. An external classical source that samples this drive distribution would reproduce the record. In the quantized mode, however, each coherent component has the vacuum quadrature width, and Eq.~(\ref{eq:classical}) restricts the possible distributions. Every $x\ne0$ leads to emission. A normalizable field assigns zero probability to $x=0$, so emission is certain.

\begin{figure}[tbp]
\includegraphics[width=\columnwidth]{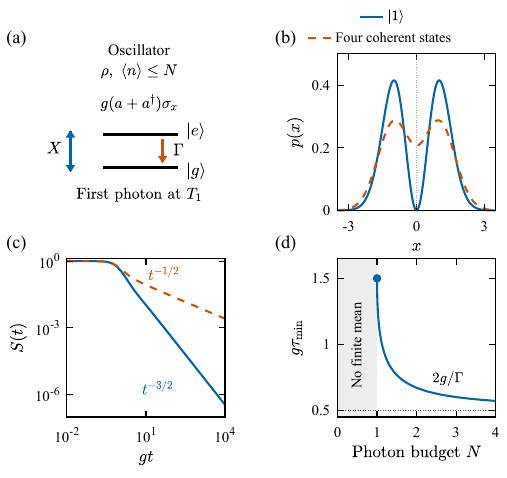}
\caption{First emission for a conserved driving quadrature ($F=\kappa=0$, $\Gamma/g=4$). (a) The oscillator quadrature drives the transition, and the first atomic photon arrives at $T_1$. (b) Quadrature densities of a single photon and an equal mixture of four coherent states with $\alpha=(\pm1\pm i)/\sqrt2$. The two preparations have the same first and second field moments. (c) Their exact survival probabilities decay as $t^{-1/2}$ for the classical mixture and $t^{-3/2}$ for the single photon. (d) Minimum full mean waiting time at budget $N$ [Eq.~(\ref{eq:frontier})]. Below one photon every state has an infinite mean. The dotted line marks the strong-drive limit $g\tau_{\min}=2g/\Gamma$.}
\label{fig:mechanism}
\end{figure}

Near zero drive the slow decay rate is $2\chi x^2$, with $\chi=4g^2/\Gamma$. At late times $t$, weak drives with decay times of order $t$ or longer lie within $\Delta x\sim(\chi t)^{-1/2}$ of zero. For a continuous density with $p_\rho(0)>0$, this interval carries weight proportional to $\Delta x$, giving a $t^{-1/2}$ survival tail. If the density vanishes quadratically, the weight is of order $(\Delta x)^3$, giving a $t^{-3/2}$ tail [Fig.~\ref{fig:mechanism}(b,c)]. The first tail has a divergent integral and the second a finite one.

Integrating the survival probability at fixed $x\ne0$ and averaging over the field gives
\begin{equation}
 \tau_x=\frac2\Gamma+\frac1{2\chi x^2},\qquad
 \tau_\rho=\frac2\Gamma+\frac{I_\rho}{2\chi},\qquad
 I_\rho=\int\frac{p_\rho(x)}{x^2}\,dx.
 \label{eq:inverse}
\end{equation}
The inverse-square moment $I_\rho$ determines the excess above the strong-drive limit $2/\Gamma$ (Supplemental Material, Sec.~S1~\cite{Supplement}).

For a coherent state, the density at zero drive is $p_\alpha(0)=\pi^{-1/2}e^{-2(\operatorname{Re}\alpha)^2}$. Every component of a classical mixture contributes positive density there. Jensen's inequality gives
\begin{equation}
 \sqrt\pi\,p_{\rm cl}(0)=\int e^{-2(\operatorname{Re}\alpha)^2}d\mu
 \ge e^{-2N}>0.
 \label{eq:jensen}
\end{equation}
Thus $\tau_{\rm cl}=\infty$ at $F=0$. A single photon has $p_1(x)=2x^2e^{-x^2}/\sqrt\pi$ and $I_1=2$, giving
\begin{equation}
 \tau_1=\frac2\Gamma+\frac1\chi.
 \label{eq:single}
\end{equation}
For a single photon, the tail $S_1(t)\sim(2\chi t)^{-3/2}$ gives a finite mean waiting time but a divergent variance. For a smooth density with $p(0)>0$, the tail is $S(t)\sim p(0)\sqrt{\pi/(2\chi t)}$. The preparations in Fig.~\ref{fig:mechanism}(b,c) have identical unconditional field means and covariances at every time, yet their emission tails differ (Supplemental Material, Sec.~S1.2).

If each emitted photon is collected independently with efficiency $0<\eta\le1$, the static mean time to the first detection increases by a factor $1/\eta$ (Supplemental Material, Sec.~S1). At $F>0$ we take collection to be ideal.

\textit{The energy cost of a node.---}For a pure field with wavefunction $\psi(x)$, the conjugate quadrature $P=(a-a^\dagger)/(i\sqrt2)$ has second moment $\langle P^2\rangle=\int|\psi'|^2dx$. Through $n=(X^2+P^2-1)/2$, variation of the wavefunction along $x$ costs photons. A finite-energy wavefunction is continuous, so its inverse-square moment can be finite only if $\psi(0)=0$. This node also suffices by the half-line Hardy inequality $I_\psi\le4\int|\psi'|^2dx$. For a mixture, the condition applies to every occupied wavefunction (Supplemental Material, Sec.~S1).

The node imposes a zero boundary on each half-line. Odd reflection doubles both the energy and the norm squared of a wavefunction restricted to one half. After normalization the extension is odd, and its energy is at least that of $|1\rangle$, the lowest odd oscillator state. Weighting the two halves by their probabilities thus gives $\langle n\rangle\ge1$. Expanding $\|\psi'+(x-s/x)\psi\|^2\ge0$ and optimizing over real $s$ gives a bound at higher budgets. For $I=I_\rho<\infty$,
\begin{equation}
 N\ge\frac12+\frac I8+\frac1{2I}\ge1.
 \label{eq:resource}
\end{equation}
This inequality extends to mixtures. The state $|1\rangle$ attains the one-photon threshold. At $N\ge1$ the shortest mean is
\begin{equation}
 \min_{\langle n\rangle\le N}\tau
 =\frac2\Gamma+\frac{(\sqrt N-\sqrt{N-1})^2}{\chi}.
 \label{eq:frontier}
\end{equation}
The minimizing wavefunctions are the half-line solutions of a singular oscillator~\cite{Thirulogasanthar2004} (Supplemental Material, Sec.~S1).

A fixed atomic detuning preserves the threshold and the minimizing states (Supplemental Material, Sec.~S1.3).

\textit{Finite observation below one photon.---}Let $K_B(x)$ be the probability at fixed drive $x$ that the first emission occurs in a set of times $B$. Reversing the drive changes the sign of the excitation amplitude, so only the even part of the field density contributes. For a coherent state with quadrature displacement $d=\sqrt2\operatorname{Re}\alpha$, this even part is $p_0(x)e^{-d^2}\cosh(2dx)$, where $p_0$ is the vacuum density. Since $\cosh(2dx)\ge1$, averaging as in Eq.~(\ref{eq:jensen}) and integrating against $K_B(x)\ge0$ gives
\begin{equation}
 \Pr\nolimits_{\rm cl}(T_1\in B)\ge e^{-2N}\Pr\nolimits_0(T_1\in B).
 \label{eq:eventbound}
\end{equation}
Write $c=e^{-2N}$. For trials still waiting at the deadline, $B=(T,\infty)$ and $S_{\rm cl}(T)\ge cS_0(T)$. Integration gives
\begin{equation}
 M_{\rm cl}(T)\ge cM_0(T).
 \label{eq:finitewitness}
\end{equation}
For $0<N<1$, consider $|\phi_N\rangle=\sqrt{1-N/2}\,|0\rangle+\sqrt{N/2}\,|2\rangle$. At the origin the two-photon wavefunction has the opposite sign to the vacuum wavefunction. A two-photon probability of order $N$ thus reduces the density at zero drive by an interference term of order $\sqrt N$,
\begin{equation}
 \frac{p_{\phi_N}(0)}{p_0(0)}
 =\left(\sqrt{1-N/2}-\frac{\sqrt N}{2}\right)^2
 =1-\sqrt N+O(N).
 \label{eq:partial}
\end{equation}
The best possible small-$N$ reduction is $2\sqrt{N\ln 2}+O(N)$ (Supplemental Material, Sec.~S1.1). The smaller coefficient of the vacuum--two-photon superposition already suffices to exceed the largest classical reduction, $1-c=2N+O(N^2)$, attained by the real coherent amplitude $\sqrt N$. For every $0<N<1$, the density ratio in Eq.~(\ref{eq:partial}) is positive but below $c$ [Fig.~\ref{fig:window}(a)]. The full mean still diverges. The survival probability retains its $t^{-1/2}$ tail with a reduced coefficient. As the surviving trials sample a narrowing interval around zero, $R_S=S_{\phi_N}/S_0$ approaches the density ratio. The truncated-mean ratio $R_M=M_{\phi_N}/M_0$ has the same limit because $M_0(T)$ diverges and any fixed early interval contributes a vanishing fraction of it. Both ratios therefore fall below $c$ at sufficiently late deadlines. For $\alpha=\sqrt N$, $S_\alpha(T)/S_0(T)\to c$, so the common factor is optimal.

The survival ratio uses a single deadline. The truncated-mean ratio averages it over earlier times,
\[
 R_M(T)=\frac{\int_0^T S_0(t)R_S(t)\,dt}{\int_0^T S_0(t)\,dt}.
\]
The early values of $R_S$ keep its running average above $c$ longer in this example. At $N=0.1$ and $gT=4$, a count of trials still waiting gives $24.63\%$ for the superposition, below the classical bound of $28.89\%$.

The mean has a tighter classical bound. The density left after subtracting $cp_0(x)$ from the even classical density has weight $1-c$. Each of those trials still waits at least $(1-e^{-\Gamma T})/\Gamma$ on average, since its emission rate is at most $\Gamma$. Thus
\[
 M_{\rm cl}(T)\ge B_M(T)=cM_0(T)+(1-c)(1-e^{-\Gamma T})/\Gamma .
\]
At $gT=4$, $gM_{\phi_N}\simeq1.935$ is below $gB_M\simeq1.978$. With independent detection efficiency $\eta$ at $F=0$, the added term uses $\eta\Gamma$ and the vacuum reference is measured at the same $\eta$ (Supplemental Material, Sec.~S1.1).

At $N=0.1$ the vacuum--two-photon superposition has a larger quadrature variance than any allowed classical state, which favors early emission. To hold the first and second moments fixed, we compare a vacuum--four-photon superposition with a phase-averaged coherent state. At $gT=20$ the superposition still leaves $12.64\%$ waiting, below the $12.91\%$ bound for all classical inputs (Supplemental Material, Sec.~S1.1~\cite{Weedbrook2012}).

The same distinction holds for a probe driven by a conserved quadrature whose truncated mean is even in $x$, provided the conditional full mean grows as $x^{-2}$ near zero and stays bounded outside each neighborhood of zero. A resonant linear cavity with photon counting at its output is one example (Supplemental Material, Sec.~S1.1).

\textit{Rotation, preparation, and loss.---}At $F>0$ the drive rotates during a trial. For coherent and single-photon inputs at $F=0$, conditioning on no emission narrows the width in $X$ to $\Delta X\sim(\chi t)^{-1/2}$ and broadens the conjugate width to $\Delta P\sim(\chi t)^{1/2}$. Rotation transfers a spread of order $Ft\Delta P$ into $X$. This changes the drive in surviving trials once $Ft\Delta P$ reaches $\Delta X$, at a time of order
\begin{equation}
 t_F=(\chi F)^{-1/2}.
 \label{eq:timescale}
\end{equation}
Integrating the static classical $t^{-1/2}$ tail up to $t_F$ gives a contribution of order $\sqrt{t_F/\chi}\propto F^{-1/4}$ at fixed $g$ and $\Gamma$. The single-photon tail is integrable.

For $F\to0^+$ at fixed $g,\Gamma>0$ and finite budget $N$, take an observation time $T_F=Ut_F$ with fixed $U>0$. The full dynamics gives
\begin{align}
 \inf_{\rho_{\rm cl}:\langle n\rangle\le N}M_{\rho_{\rm cl}}(T_F)
 &\sim e^{-2N}C(U)\chi^{-3/4}F^{-1/4},\label{eq:classicalasym}\\
 M_1(T_F)&\longrightarrow\frac2\Gamma+\frac1\chi.
 \label{eq:quantumasym}
\end{align}
The coherent amplitude $\sqrt N$ attains the leading classical minimum, with $C(U)>0$ given in Sec.~S2. The budget limits the probability of bright pulses even in mixtures that vary with $F$. A single photon is within budget for $N\ge1$.

For a fixed finite superposition of number states, or a finite mixture of such superpositions, the ratio to the vacuum truncated mean has a limit independent of $U$,
\begin{equation}
 \lim_{F\to0^+}\frac{M_\rho(T_F)}{M_0(T_F)}
 =\frac{p_\rho(0)}{p_0(0)}=\sqrt\pi\,p_\rho(0).
 \label{eq:vacratio}
\end{equation}
Hence $|\phi_N\rangle$ retains its advantage at sufficiently weak rotation for each $0<N<1$, as measured by the truncated mean on $T_F$. Section~S2 gives the extension to smooth inputs with sufficient decay, and Fig.~S3 shows finite-frequency corrections.

\begin{figure}[tbp]
\includegraphics[width=\columnwidth]{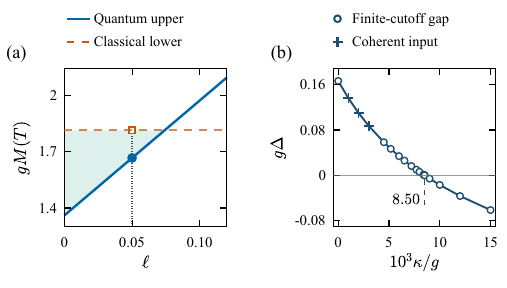}
\caption{Truncated mean at $F/g=0.003$, $\Gamma/g=4$, $gT=2/\sqrt{0.003}$, and classical budget $N=1$. (a) Upper bound for $\rho_\ell=(1-\ell)|1\rangle\langle1|+\ell|0\rangle\langle0|$ and lower bound for every allowed classical field at $\kappa=0$. (b) Gap $\Delta=\inf_{\rm cl}M_{\rm cl}(T)-M_{\rho_{0.05}}(T)$ at $5\%$ vacuum as the oscillator loss rate $\kappa$ increases. Circles mark midpoints of finite-cutoff bounds, and crosses compare with explicit coherent states. The line joins the samples, and the vertical mark locates the first zero of the gap within the bracket in Sec.~S8.5. Positive gaps favor the prepared field. Bounds in the full oscillator space locate the first loss of this advantage near $\kappa/g=0.0085$ (Supplemental Material, Secs.~S4 and S8.5).}
\label{fig:finite}
\end{figure}

A preparation with vacuum fraction $\ell$ has state $\rho_\ell=(1-\ell)|1\rangle\langle1|+\ell|0\rangle\langle0|$ and mean occupation $1-\ell$. Its density at zero drive is $\ell p_0(0)$. At $F=\kappa=0$, any $0<\ell\le1$ therefore restores the divergence of the full mean, although the field remains nonclassical for $\ell<1$~\cite{Lvovsky2002}. On the finite window $T_F$, Eqs.~(\ref{eq:classicalasym}) and~(\ref{eq:vacratio}) give, for fixed $U$, $0<\ell\le1$, and common budget $N\ge1-\ell$,
\begin{equation}
 \lim_{F\to0^+}
 \frac{\inf_{\rho_{\rm cl}:\langle n\rangle\le N}M_{\rho_{\rm cl}}(T_F)}
      {M_{\rho_\ell}(T_F)}
 =\frac{e^{-2N}}{\ell}.
 \label{eq:noisyratio}
\end{equation}
At sufficiently weak rotation the imperfect preparation gives the shorter wait for $\ell<e^{-2N}$ and the coherent amplitude $\sqrt N$ for $\ell>e^{-2N}$. The leading truncated means agree at $\ell=e^{-2N}$, or $13.53\%$ vacuum at $N=1$ (Supplemental Material, Sec.~S2).

At finite rotation the coherent-state truncated mean $m(\alpha)=M_{|\alpha\rangle}(T)$ depends on both quadratures. If $m(\alpha)\ge a-b|\alpha|^2$ for all $\alpha$ with $b\ge0$, averaging over any allowed mixture gives $M_{\rm cl}\ge a-bN$~\cite{Rivas2009,Kovtoniuk2024,Wassner2025}. In Fig.~\ref{fig:finite}(a) the resulting bound is $gM_{\rm cl}\ge1.812$ at $N=1$. The preparation with $5\%$ vacuum uses $0.95$ photons on average and gives $gM_{\rho_{0.05}}\le1.667$. Direct propagation tightens the bound on the difference to $g(M_{\rm cl}-M_{\rho_{0.05}})>0.160$ (Supplemental Material, Secs.~S3--S4).

Unbalanced sidebands preserve the static one-photon threshold when the red drive is stronger and remove the divergence when the blue drive is stronger. The finite-window advantage at the parameters of Fig.~\ref{fig:finite}(a) persists at the two tested imbalances of $\pm1\%$ (Supplemental Material, Secs.~S5 and S7~\cite{Lim2026}).

An unmonitored zero-temperature bath with jump $\sqrt\kappa\,a$ gives the driving quadrature a diffusive spread $\sim\sqrt{\kappa t}$ at $F=0$. It reaches the static width $(\chi t)^{-1/2}$ of surviving trials at $t_\kappa\sim1/\sqrt{\chi\kappa}$. A stationary dark state under damping would require vacuum and an atom in its ground state. From that state the blue sideband excites the atom and adds a quantum to the oscillator. For any finite $F\ge0$, $\kappa>0$ makes the full mean finite for finite-energy inputs (Supplemental Material, Sec.~S8).

For the $5\%$ vacuum preparation in Fig.~\ref{fig:finite}(b), a lower bound for all classical mixtures and an explicit coherent state bracket the first loss of advantage near $\kappa/g=0.0085$ (Supplemental Material, Sec.~S8.5). At $F=0$, the exact vacuum bound continues to hold with a reference at the same loss rate. As $\kappa\to0^+$, the minimum classical full mean grows as $\kappa^{-1/4}$ at fixed budget, while the single-photon mean tends to $2/\Gamma+1/\chi$. The density ratio in Eq.~(\ref{eq:vacratio}) also describes the common weak-rotation and weak-loss window $T=U/\sqrt{\chi\max(F,\kappa)}$ at fixed $U>0$ (Sec.~S8).

{\clubpenalty=10000\relax\textit{Conclusion.---}Two first-emission records with divergent means can have measurably different tails. For a conserved driving quadrature, making the mean finite costs at least one photon on average because the field must have a node at zero drive. Below this threshold, interference can still suppress long waits enough for a vacuum-calibrated deadline count to rule out every coherent-state mixture of the same mode within budget.\par}

\begin{acknowledgments}
This work was supported by the National Natural Science Foundation of China (Grant Nos.~12675024 and 12275193).
\end{acknowledgments}

\textit{Data availability.---}The data supporting the findings of this study are available from the corresponding author upon reasonable request.

\bibliographystyle{apsrev4-2}

\end{document}